\documentclass[journal]{IEEEtran}
\usepackage{cite}
\usepackage[caption=false,font=footnotesize]{subfig}
\newsavebox{\probecol}
\usepackage{amsmath,amssymb}
\usepackage{graphicx}
\usepackage{array}
\usepackage[hyphens]{url}
\usepackage[utf8]{inputenc}
\usepackage[T1]{fontenc}
\usepackage{siunitx}
\usepackage{float}
\usepackage{dblfloatfix}
\graphicspath{{figs/}}

\begin{document}

\title{A Building-Informed Surrogate Model for the Temporal Shape of Outdoor RF-EMF Exposure}

\author{Paul~Lagouanelle,
        Shanshan~Wang,~\IEEEmembership{Member,~IEEE,}
        Saif~Aleslam~Salem~Mohammed~Meftah,
        Yukun~Liu,
        and~Joe~Wiart,~\IEEEmembership{Senior~Member,~IEEE}%
\thanks{This work has been submitted to the IEEE for possible publication. Copyright may be transferred without notice, after which this version may no longer be accessible.}%
\thanks{This work was supported in part by the European project GOLIAT and SEAWAVE through the Horizon Europe Research and Innovation Programme under grants 101057262 and 101057622, respectively. (Corresponding author: Paul Lagouanelle.)}%
\thanks{The authors are with the Chaire C2M, LTCI, Télécom Paris, Institut Polytechnique de Paris, 91120 Palaiseau, France (e-mail: paul.lagouanelle@telecom-paris.fr; shanshan.wang@telecom-paris.fr; saif.meftah@telecom-paris.fr; yukun.liu@telecom-paris.fr; joe.wiart@telecom-paris.fr).}}

\markboth{PREPRINT SUBMITTED TO IEEE TRANSACTIONS ON ANTENNAS AND PROPAGATION}%
{Lagouanelle \MakeLowercase{\textit{et al.}}: Building-Informed Surrogate Model for the Temporal Shape of RF-EMF Exposure}

\maketitle

\begin{abstract}
Outdoor radio-frequency electromagnetic field (RF-EMF) exposure varies over the day, the week and the season with human activity, and its temporal shape differs from one site to another. The goal of this article is to explore the records of 116 monitoring probes in nine French cities to build a model able to predict the variation of RF-EMF exposure from open data only. The electric field is split into a site level, a global calendar curve and a site deviation from that curve, and the deviation proves specific to each site and repeatable from week to week. A building-informed shape model is proposed to predict the deviation from environmental features and improves on the global curve at held-out probes, mainly on term weekdays, when offices and housing differ most. Its 90\% prediction band is reliable on average, and most of its width comes from site behavior that two building features cannot capture, which richer local data could reduce. Combined with the past level of a probe, the model forecasts the time series of a future week better than a naive prediction at most probes.
\end{abstract}


\section{Introduction}

\begin{figure*}[!t]
\centering
\setcounter{subfigure}{1}%
\sbox{\probecol}{\begin{minipage}[b]{0.56\textwidth}%
\centering
\subfloat[]{\includegraphics[width=\linewidth]{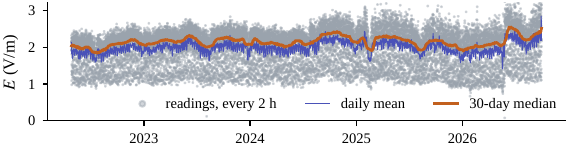}\label{fig:probe_series}}\\[-2pt]
\subfloat[]{\includegraphics[width=\linewidth]{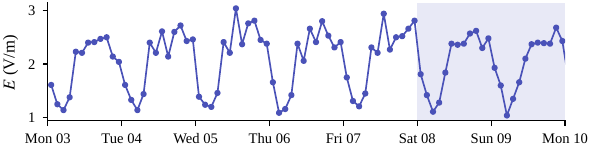}\label{fig:probe_week}}%
\end{minipage}}%
\setcounter{subfigure}{0}%
\subfloat[]{\includegraphics[height=\ht\probecol]{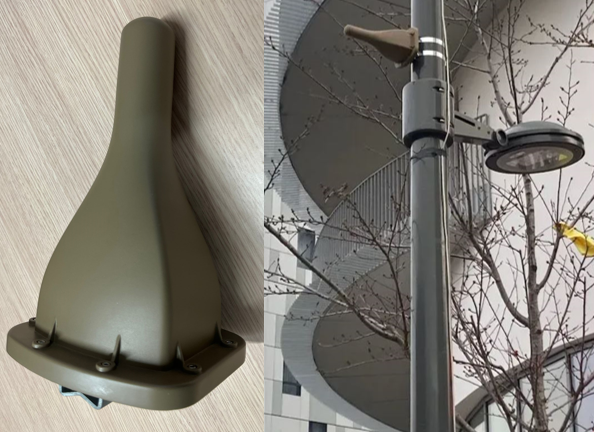}\label{fig:probe_photo}}%
\hfill
\usebox{\probecol}%
\caption{(a) Monitoring probe installed on a street pole in Massy. (b) Readings of probe Massy\_04 after quality control, April 2022 to September 2026, with their daily mean and 30-day median. (c) One term week of the same probe, 3--9 March 2025, with the weekend shaded.}
\label{fig:probe}
\end{figure*}

\IEEEPARstart{T}{he} radio-frequency electromagnetic field (RF-EMF) in a street, which regulators limit \cite{icnirp2020,ieeec951} and assess with standardized procedures \cite{iec62232}, rises and falls with the use of the mobile network. Base stations transmit a power that follows their load and stays below its theoretical maximum \cite{thors2017mimo,colombi2020}, and that load follows the rhythm of the city: office areas carry far more traffic on weekdays than at weekends \cite{wang2015traffic}. Monitoring probes installed on street furniture now record this rhythm for years at fixed sites \cite{jawad2024,tencountries2026,greece5g2025} (Fig.~\ref{fig:probe}). The temporal variation of exposure at a site should therefore depend on the kind of place around it.

The temporal shape matters in practice: a spot measurement lasts a few minutes, and converting it into a daily or weekly average requires knowing how the field varies at that site, which current exposure models do not provide. Spatial models predict a level from base-station data \cite{buergi2010,beekhuizen2013,zhang2026exposnet}, which are often incomplete or not available in most countries but do not care about the time variation of the exposure. Models that include time apply one network-wide profile to a whole district \cite{aerts2018}, combine sensors with an antenna register \cite{wang2020ann}, or rely on operator counters \cite{colombi2013,varsier2015}, so none describes how the surroundings of a particular site shape its cycle. A preliminary study \cite{lagouanelle2026} predicted time series from environment clusters, but mixed the level with the shape and gave no uncertainty. How the temporal shape at a site departs from a common profile, predicted from open data and with a calibrated uncertainty, therefore remains an open problem (Section~\ref{sec:related}).

This paper builds such a model from the records of 116 monitoring probes in nine French cities. The field of each probe is written as a site level times a global calendar curve times a site deviation, and the deviation is predicted from the buildings around the site, taken from open global data \cite{gba}. The model therefore needs no antenna register, no traffic counters and no population or mobility data, and it can run wherever building footprints and heights exist. Street-network features \cite{boeing2017osmnx} were also tested as inputs and dropped. The paper makes three contributions:
\begin{enumerate}
\item A decomposition of the field into a site level, a global calendar curve over 48 calendar cells and a site deviation, which holds across cities and repeats from week to week, so that the shape can be predicted apart from the level.
\item A building-informed shape model that predicts the site deviation from two open building features through a few deviation patterns and a ridge regression, compared on held-out probes with more flexible regressors and with curves built from the probes of each city, and used to forecast the time series of a future week.
\item A prediction band in each calendar cell, calibrated on average over sites, with an analysis of where it fails and of the sources of its width.
\end{enumerate}
Section~\ref{sec:related} reviews related work. Section~\ref{sec:data} presents the probes, the decomposition and the environment features, Section~\ref{sec:model} the surrogate model, its uncertainty band and its validation, and Section~\ref{sec:results} the results.

\section{Related Work}\label{sec:related}

\subsection{Spatio-Temporal Exposure Models}

Few studies predict exposure in space and time together, and each depends on data that limit its reach. Wang and Wiart map the exposure in time and space with neural networks trained on sensor and drive-test measurements \cite{wang2020ann}. Their input parameters include the positions and orientations of the antennas from a public database in France, but for most countries, such base station information is often not publicly available, which prevents the global use of this model. Varsier et al.\ build an exposure index that combines radio-planning predictions with user traffic over the day \cite{varsier2015}, but both inputs come from the operator. Aerts et al.\ come closest to a transferable temporal model \cite{aerts2018}: they learn a profile over the hour of the day and the day of the week from a fixed exposimeter network in one district of Santander and apply it at every location of that district, which lowers the temporal bias of a time-blind surrogate by up to 50\%. The profile, however, belongs to the network and not to the environment of each site, so every location of the district receives the same shape, and its transfer to other areas is left open. Purely spatial models, from geospatial propagation \cite{buergi2010,beekhuizen2013} to deep learning on building and base-station data \cite{zhang2026exposnet,phy2exposnet}, return one value per location; trained on one 6-minute reading per site, the land-use model of eight French cities \cite{kiouvrekis2025} could not include time even in principle. Our preliminary study \cite{lagouanelle2026} did predict a temporal variation at unmonitored sites, but from discrete environment clusters, with the level and the shape mixed and no uncertainty band. The gap is therefore twofold: a site-specific temporal shape predicted from open data alone, and a calibrated uncertainty for each predicted value.

\subsection{From Urban Activity to Exposure Cycles}

Monitoring networks \cite{tencountries2026,greece5g2025,jawad2024} and personal exposimeters \cite{bolte2012} show that exposure follows a daily and weekly cycle, lower at night and at weekends, and exposimeter studies find that this cycle differs between environment types \cite{birks2018,urbinello2014,joseph2010}. These studies describe the cycle where it is measured. Forecasters that extrapolate the past of a probe's own series \cite{nguyen2024,mootoo2026} need a record at the target, and the classification of base stations as business or residential from their curves \cite{silvi2001} also needs the curve first. The prediction of the temporal shape at a site without a record remains largely unexplored.

Indeed, the cycle follows the load of the serving cells, which network counters give directly \cite{colombi2013} and exposure indices combine with radio-planning predictions \cite{varsier2015}, both from operator data, which is again rarely publicly available. That network load follows the urban environment as cell-tower traffic falls into patterns that map to residential, business, transport and entertainment areas \cite{wang2015traffic,xu2017}. For example in \cite{furno2017tale}, mobile traffic in ten cities shows land-use signatures that recur across different cities. Especially the density and mix of land use change the daily profile of activity \cite{toole2012landuse,jacobs2014}. Traffic can even be generated for cities without traffic history, from an urban knowledge graph \cite{zhang2023kdd} or knowledge-enhanced generative models \cite{hui2023}, and building counts and volumes track the population around a site \cite{biljecki2016}. Open building data could therefore stand in for traffic data and predict how the temporal shape of a site departs from the common cycle.

\begin{figure*}[!t]
\centering
\subfloat[]{\includegraphics[height=2.15in]{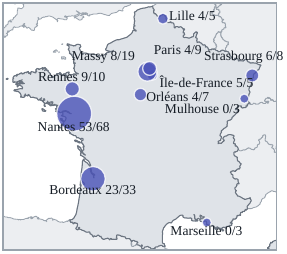}\label{fig:map_france}}%
\hfil
\subfloat[]{\includegraphics[height=2.15in]{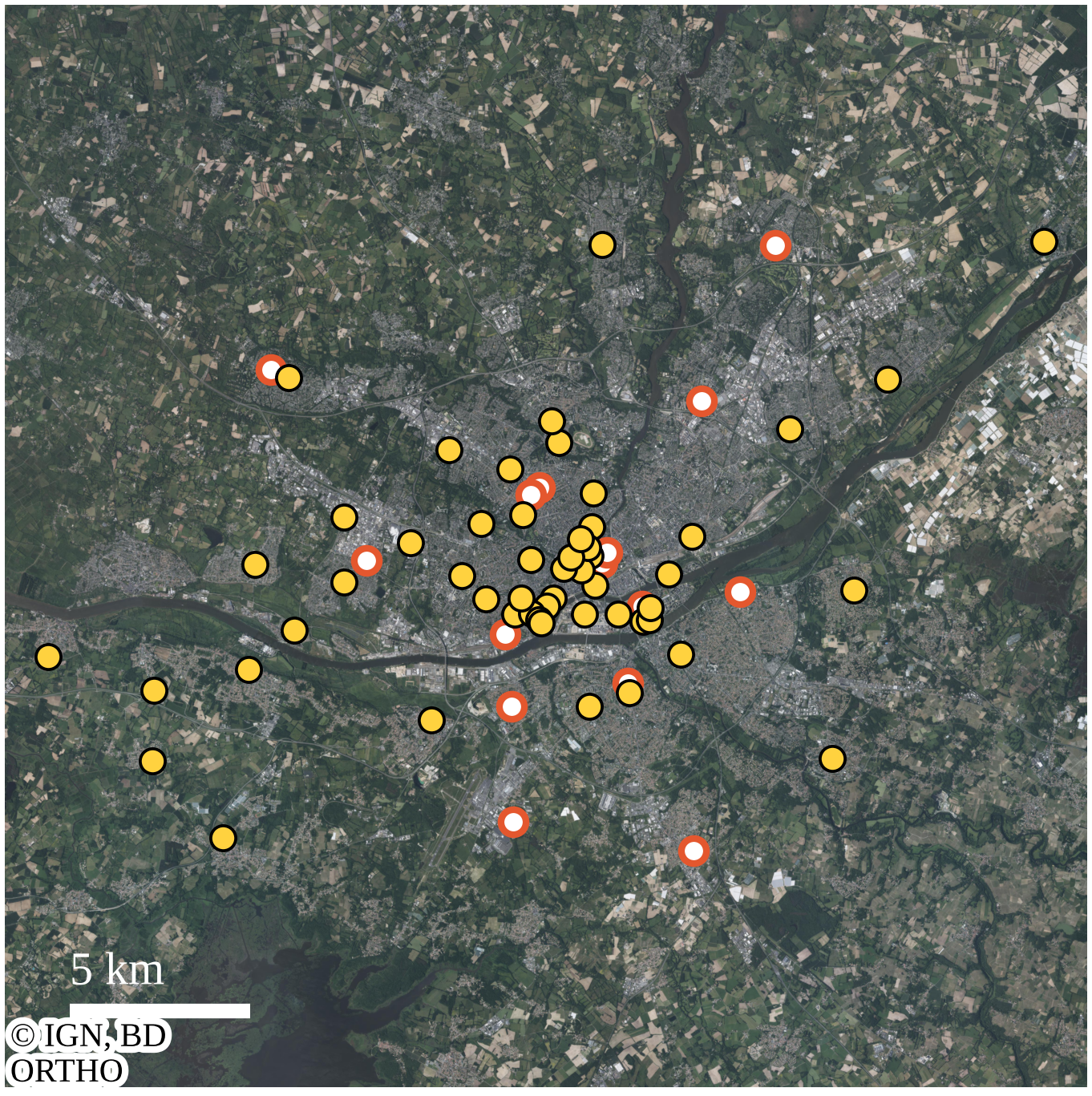}\label{fig:map_nantes}}%
\hfil
\subfloat[]{\includegraphics[height=2.15in]{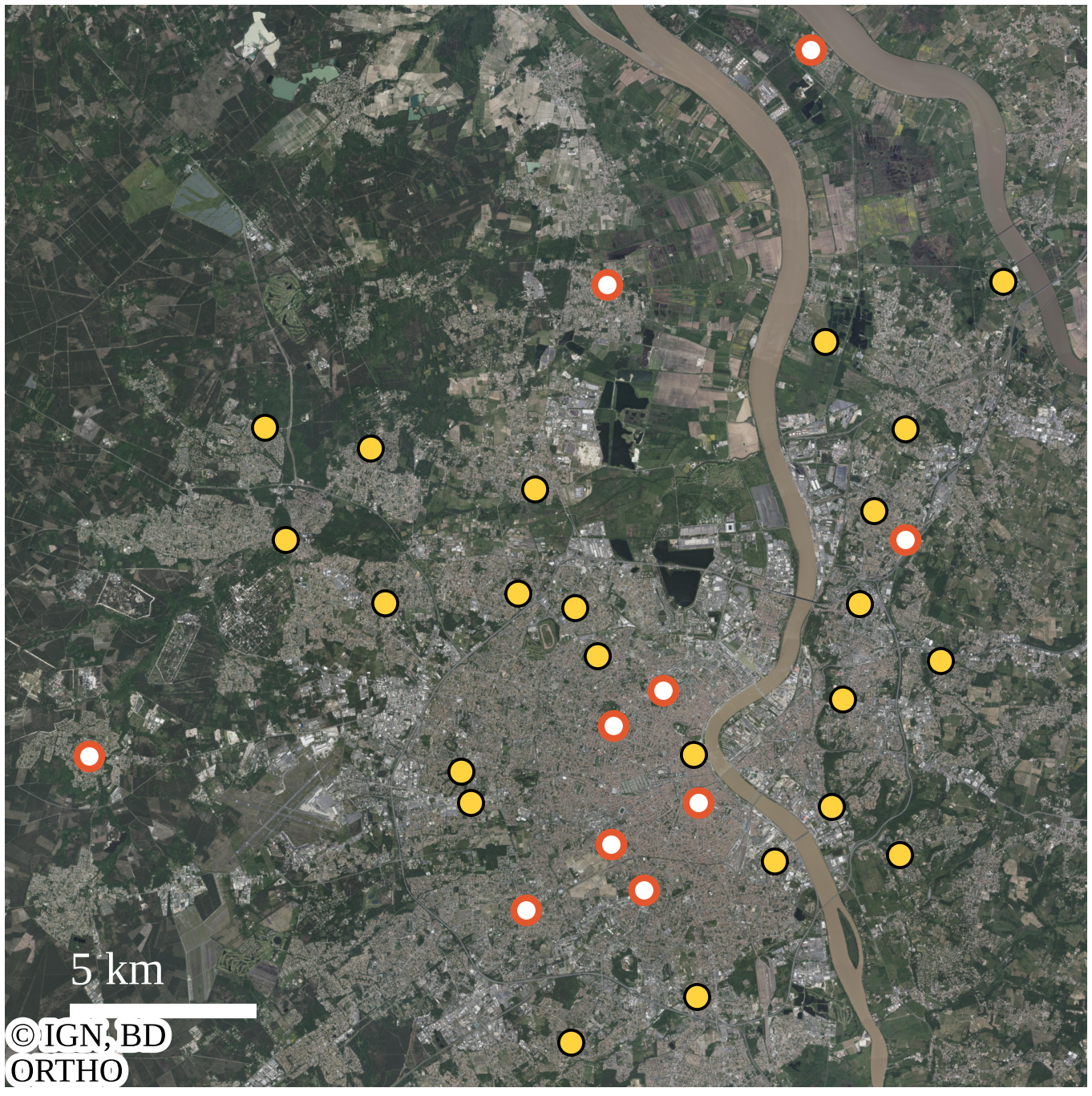}\label{fig:map_bordeaux}}
\caption{(a) The 170 probes grouped by city, with the number retained after quality control over the total. (b) Nantes (53 of 68 probes kept) and (c) Bordeaux (23 of 33). Yellow markers: probes retained after quality control; white markers: excluded probes.}
\label{fig:map}
\end{figure*}

\section{Data and Shape Decomposition}\label{sec:data}

\subsection{Monitoring Probes}

This work relies on the study of timeseries data collected from autonomous monitoring probes in many French cities installed by city councils, the ANFR and the C2M chair of Télécom Paris. Each probe measures the three components of the electric field between \SI{80}{\mega\hertz} and \SI{6}{\giga\hertz} and reports the E-field level integrated over the whole band. The probes sit on street furniture (Fig.~\ref{fig:probe}a) and record every two hours, a 6-minute average with a measurement sensitivity of \SI{0.3}{\volt\per\meter}. An example of the recorded timeseries from a probe installed in Massy is displayed on Fig.~\ref{fig:probe}b recording between April 2022 and September 2026. When analyzing the complete timeseries or a specific week (Fig.~\ref{fig:probe}c), a seasonal shape, a weekly shape and a daily shape can be observed easily, with on this case a regular trough of about \SI{1.2}{\volt\per\meter} during the night and an evening peak near \SI{2.5}{\volt\per\meter}.

We collected the records of 170 probes spread in 11 cities from three different sources (Table~\ref{tab:sources}, Fig.~\ref{fig:map}): the open feed of Nantes Métropole \cite{nantes_opendata}, the ANFR open data \cite{anfr_opendata} and the C2M sensors in Massy \cite{wang2025massy}. Each series is screened for faults that would not average out in a cell mean. The tests are applied in the following order, and each probe is counted under the first test it fails. (i) Incomplete calendar: at least one of the 48 cells holds fewer than 10 readings (15 probes, 13 of them missing only the 04--06~h bin that the older probe generation does not record). (ii) Level jump: the de-trended daily level shifts by a factor of 1.5 or more, mostly within 14 days, and stays there for 90 days on each side, so that the correct calibration cannot be known (16 probes). (iii) Floor: 5\% or more of the readings lie at 0.00--0.03~V/m, below the measurement sensitivity (8 probes). (iv) Noise: the random error of a cell value exceeds 10\% for an error of 0.3~V/m per reading (8 probes). Three further tests look at the calendar shape of the probe itself: (v) a shape correlation below 0.8 between the even and the odd weeks of the record (no probe left after the previous tests), (vi) a seasonal hour-of-day anomaly against the network (4 probes), and (vii) inspection (3 probes). Of the 170 probes, 116 remain, in nine cities, and 2.09 million of the 2.96 million readings of Table~\ref{tab:sources} belong to them.

\begin{table}[!t]
\caption{Data Sources of the 170 Probes}
\label{tab:sources}
\centering
\footnotesize
\setlength{\tabcolsep}{2pt}
\begin{tabular}{lrrrl}
\hline
Source & Probes & Retained & Readings & Span \\
\hline
Nantes Métropole feed \cite{nantes_opendata} & 68 & 53 & 1,094,187 & 2020-03--2026-09 \\
ANFR open data \cite{anfr_opendata} & 83 & 55 & 1,582,279 & 2020-02--2026-09 \\
C2M probes, Massy \cite{wang2025massy} & 19 & 8 & 282,721 & 2022-04--2026-09 \\
\hline
All sources & 170 & 116 & 2,959,187 & 2020-02--2026-09 \\
\hline
\end{tabular}
\end{table}

\begin{figure}[!htb]
\centering
\includegraphics[width=\columnwidth]{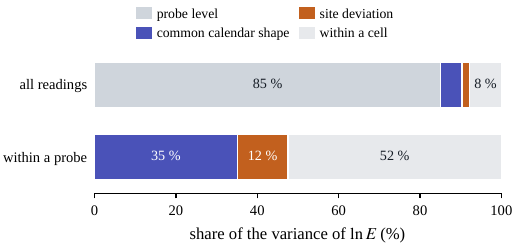}
\caption{Variance of the log readings of the 116 probes retained, split into probe level, common calendar shape, site deviation and variation within a cell; the lower bar leaves the level out.}
\label{fig:variance}
\end{figure}

\begin{figure*}[!t]
\centering
\includegraphics[width=\textwidth]{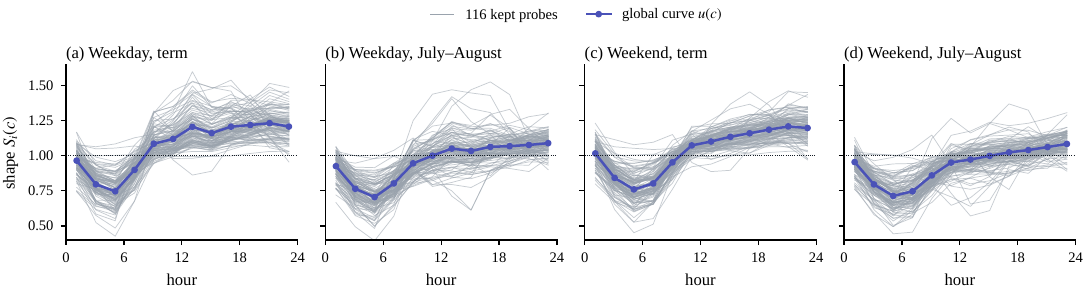}
\caption{Shapes of the 116 probes retained (gray) and the global curve, for the four day types: (a) weekday in term time, (b) weekday in July--August, (c) weekend in term time, (d) weekend in July--August.}
\label{fig:shapes}
\end{figure*}

\subsection{Level, Global Curve and Site Deviation}\label{sec:shape}

We write the field of probe $i$ as a site level $L_i$ times a calendar shape $S_i\big(c(t)\big)$:
\begin{equation}
E_i(t) = L_i \, S_i\big(c(t)\big)
\label{eq:model}
\end{equation}
where $c(t)$ is the calendar cell at time $t$. A cell combines three factors: the two-hour bin of the day (12 values), the day type, weekday or weekend (2 values), and the period of the year, term time or July--August (2 values), where term time denotes the ten months outside July and August. The $12 \times 2 \times 2 = 48$ cells form the coarsest calendar that captures both the weekly and the summer variation of the shape, as the calendar-resolution analysis below shows. Averaging the readings of probe $i$ in each cell gives $\bar E_i(c)$, from which we take the level and the shape of the probe:
\begin{equation}
L_i = \frac{1}{48}\sum_{c} \bar E_i(c), \qquad S_i(c) = \frac{\bar E_i(c)}{L_i}
\label{eq:levelshape}
\end{equation}
The decomposition in \eqref{eq:model}, with its 48 cells and the split of the shape into a global curve and a site deviation, can be justified with the following analysis:

\paragraph{Level} On the 116 probes retained, the probe level holds 85\% of the variance of the log readings (Fig.~\ref{fig:variance}) and ranges from 0.17 to 4.1~V/m. Writing $\log E_i(t) = \log L_i + \log u(c) + d_i(c) + \varepsilon_i(t)$, with the global curve $u$ and the site deviation $d_i$ defined in \eqref{eq:curve} and \eqref{eq:deviation}, the variance of the log readings splits into the probe level (85\%), the global curve (5\%), the site deviation (2\%) and the variation of the readings within a cell (8\%). Various spatial models presented earlier are already addressing the estimation of the mean exposure level. Our work focuses on the prediction of the calendar shape only.

\begin{figure}[!htb]
\centering
\includegraphics[width=\columnwidth]{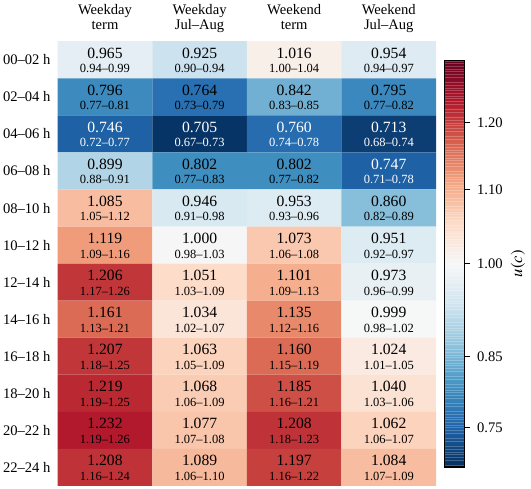}
\caption{The 48-cell global curve $u(c)$ from 116 probes with the 95\% interval.}
\label{fig:heatmap}
\end{figure}

\paragraph{Global curve $u(c)$} Within a probe, the calendar cells explain 48\% of the variance of the two-hour readings, and the common shape holds 74\% of that part and the site deviations 26\%. The probe shapes scatter around one form (Fig.~\ref{fig:shapes}), which we take as the global curve $u(c)$, the weighted mean of the probe shapes rescaled to a mean of 1 over the 48 cells:
\begin{equation}
u(c) \propto \frac{\sum_i w_i\, S_i(c)}{\sum_i w_i}, \qquad w_i = \frac{1}{\sigma_s^2 + \sigma_i^2}
\label{eq:curve}
\end{equation}
where $\sigma_s^2$ is the between-site variance of the log shape and $\sigma_i$ the relative random error of the cell values of probe $i$ for an assumed error of 0.3~V/m per reading. When looking at the heatmap of the 48 cells from the available sensors (Fig.~\ref{fig:heatmap}), the curve shape ranges from 0.705, at 04--06~h on a July--August weekday, to 1.232, at 20--22~h on a term weekday. This shows the need to predict the shape value for a given two-hour bin of the day and for a given season of the year.

\begin{figure}[!htb]
\centering
\includegraphics[width=\columnwidth]{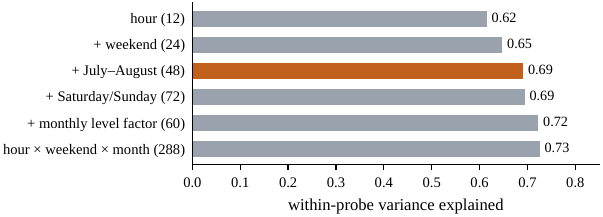}
\caption{Within-probe variance of finer calendar cells (month, weekday, Saturday or Sunday, two-hour bin) that global curves of increasing resolution explain, pooled over the 116 probes, each probe being left out of its own curve. ``+'' adds one split to the curve above; ``monthly level factor'' multiplies the 48-cell curve by one factor per month, whereas the last row gives every month its own shape. Numbers in brackets: values in each curve.}
\label{fig:resolution}
\end{figure}

\paragraph{Calendar resolution} Fig.~\ref{fig:resolution} scores global curves of increasing resolution against finer cells of month, day type and two-hour bin. Each probe $i$ is left out of its own curve: with $u^{(-i)}$ the curve built from the other 115 probes, the score is the share of the within-probe variance of the finer cells, with the probe level removed, that $u^{(-i)}$ explains, pooled over the 116 probes. The two-hour bin alone explains 0.62 of the within-probe variance. The weekend split raises it to 0.65 and the July--August split to 0.69, while separating Saturday from Sunday adds 0.003. A monthly level factor adds 0.03 but moves the level only, not the 48-cell shape, so the shape model does without it. The 48 cells are therefore the chosen calendar resolution as it is coarsest on which both splits pay while maintaining at the same time a fairly low computational cost.

\begin{figure}[h]
\centering
\includegraphics[width=\columnwidth]{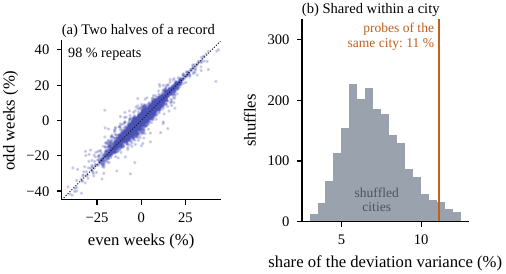}
\caption{Deviation of the probes from the global curve. (a) Deviation of each probe in each calendar cell, measured on the even and on the odd ISO weeks of its record. (b) Share of the deviation variance carried by the mean deviation curve of each city: the real cities (line) and 2,000 random assignments of the probes to cities (bars).}
\label{fig:deviationsite}
\end{figure}

\begin{figure*}[!b]
\centering
\includegraphics[width=\textwidth]{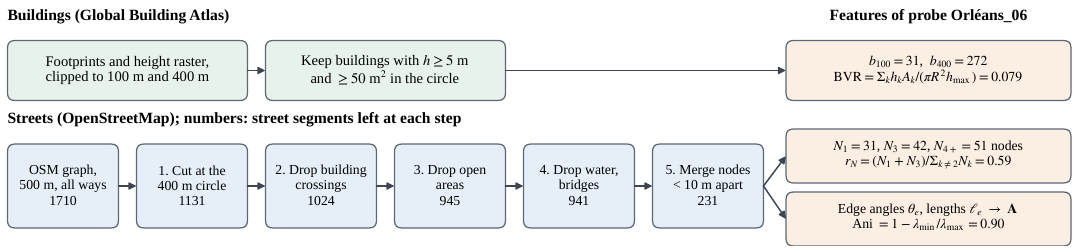}
\caption{Computation of the five features from open data. Top: buildings from the Global Building Atlas, giving $b_{100}$, $b_{400}$ and $\mathrm{BVR}$. Bottom: streets from OpenStreetMap, giving $r_N$ and $\mathrm{Ani}$, with the number of street segments left after each cleaning step. Right: the values of probe Orléans\_06, shown in Fig.~\ref{fig:envexample}.}
\label{fig:envpipe}
\end{figure*}

\begin{figure*}[!t]
\centering
\includegraphics[width=\textwidth]{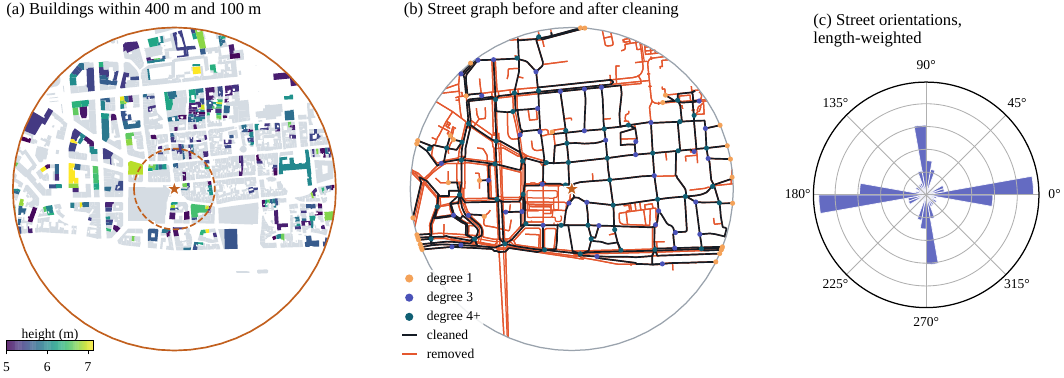}
\caption{Features of probe Orléans\_06: $b_{100} = 31$, $b_{400} = 272$, $\mathrm{BVR} = 0.079$, $r_N = 0.59$ and $\mathrm{Ani} = 0.90$. (a) Building footprints within 400~m (solid circle) and 100~m (dashed), colored by height; gray buildings fall below 5~m or 50~m$^2$ and count toward none of the building features. (b) Street graph before and after cleaning: removed edges (red), cleaned graph (black) and nodes by degree, which give $r_N$. (c) Length-weighted orientations of the cleaned edges, which give $\mathrm{Ani}$.}
\label{fig:envexample}
\end{figure*}

\paragraph{Site deviation} As shown on Fig.~\ref{fig:resolution}, most of the shape of a given probe can be predicted using the global curve $u(c)$. Hence, the goal of this work is to predict the deviation from the global curve at a given site defined as:
\begin{equation}
    d(c) = \log S(c) - \log u(c)
    \label{eq:deviation}
\end{equation}
centered over the 48 cells. Fig.~\ref{fig:deviationsite} shows that this deviation belongs to the site. The even and the odd weeks of a record give two separate time series, and 98\% of the variance of the deviation repeats between them, so measurement noise cannot explain it. The city of the probe does not explain it either: the mean deviation curve of a city carries 11\% of the variance, against 7\% for random groups of probes of the same sizes. A deviation that repeats at a site, and that its city barely explains, must come from the local environment of that site. The activities around the probe set the traffic that base stations serve, and the buildings shape how the field propagates, so features of the surrounding environment can carry part of it.

\subsection{Open Building and Street Features}\label{sec:env}

The surroundings of each probe are described with five candidate features that public environmental open data give for any site. We rely on environmental open data only, unlike antenna information, which is public in few countries, so that the features are available at any location for future predictions. The five features are the numbers of buildings within 100 and 400~m of the probe, $b_{100}$ and $b_{400}$, the built-volume ratio $\mathrm{BVR}$, and the organic ratio $r_N$ and the anisotropy $\mathrm{Ani}$ of the street network (Figs.~\ref{fig:envpipe} and~\ref{fig:envexample}). They have been chosen to account for two different sources of the temporal variation of RF-EMF exposure.

The first source is the network traffic of a cell which follows the activities of the area it covers \cite{wang2015traffic,furno2017tale,toole2012landuse}, and land-use density and mix change the profile of phone activity over the day \cite{jacobs2014}. Building counts and built volume relate to the population nearby \cite{biljecki2016}. As fine resolution of population density are rarely open data, the building size can be used as proxy, with the hypothesis that many small buildings mark housing and a few large and tall ones mark offices and commercial centers. The street layout reflects how a district grew and evolve in terms of population traffic during the day but also with holidays \cite{courtat2011,strano2012,gudmundsson2013,boeing2019}.

The second source is propagation. Indeed, building height, street width and street orientation control the mean field along urban streets \cite{ikegami1984}, and diffraction over rows of buildings sets the path loss \cite{walfisch1988}. In Amsterdam, errors in building and receiver heights and in building damping changed the predicted field more than errors in antenna power, tilt, height and direction \cite{beekhuizen2014}. This link motivates building geometry as an input for a model without antenna data. In order to mirror such information, our environmental analysis has been conducted within 400~m as beyond a typical antenna adds less than 0.02~V/m in free space to the ambient field \cite{jawad2024}.

\paragraph{Buildings} Footprints and heights come from the Global Building Atlas (GBA) \cite{gba}, with the mean of the non-zero pixels of the height raster as the height of each footprint. We keep buildings at least 5~m high with at least 50~m$^2$ inside the circle and count them within 100~m ($b_{100}$) and 400~m ($b_{400}$). The BVR compares the volume of the buildings with that of the cylinder of radius $R = 400$~m and of height equal to the tallest kept building:
\begin{equation}
\mathrm{BVR} = \frac{\sum_k h_k A_k}{\pi R^2 \, \max_k h_k}
\label{eq:bvr}
\end{equation}
where $h_k$ and $A_k$ are the height and the clipped footprint area of building $k$. It ranges from 0, without buildings, to 1, when buildings fill the cylinder, and was called the occupancy rate in \cite{lagouanelle2026}.

\paragraph{Street graph} From the OpenStreetMap graph within 500~m, downloaded through OSMnx \cite{boeing2017osmnx} and cleaned in five steps (Fig.~\ref{fig:envpipe}, bottom, and Fig.~\ref{fig:envexample}b), we compute two candidate features. The first is the organic ratio \cite{courtat2011,strano2012}:
\begin{equation}
r_N = \frac{N_1 + N_3}{\sum_{k \neq 2} N_k}
\label{eq:organic}
\end{equation}
where $N_k$ is the number of nodes of degree $k$. The second is the anisotropy coefficient of the length-weighted distribution of doubled edge angles \cite{courtat2011}:
\begin{equation}
\mathrm{Ani} = 1 - \frac{\lambda_{\min}}{\lambda_{\max}}
\label{eq:ani}
\end{equation}
where $\lambda_{\min}$ and $\lambda_{\max}$ are the eigenvalues of the second-moment matrix of that distribution. It is 0 for a uniform spread of directions and near 1 for a grid. Over the probes, the medians are $b_{100} = 5$, $b_{400} = 71$, $\mathrm{BVR} = 0.033$, $r_N = 0.75$ and $\mathrm{Ani} = 0.64$.

\section{Surrogate Model}\label{sec:model}

The building-informed shape model keeps the global curve and predicts the site deviation from environmental features; it predicts the shape and leaves the level aside. Section~\ref{sec:patterns} reduces the deviation to a few patterns, Section~\ref{sec:inputs} predicts their scores from the buildings environment to select a subset of only two relevant features, Section~\ref{sec:uq} adds the uncertainty band, and Section~\ref{sec:full} assembles the complete surrogate model.

\subsection{Deviation Patterns}\label{sec:patterns}

For each probe, we compute the deviation \eqref{eq:deviation} from the global curve, $d_i(c) = \log S_i(c) - \log u(c)$, centered over the probe's cells, which makes $d_i$ a relative difference and removes the level. A principal component analysis (PCA) of the probes $\times$ 48 cells deviation matrix writes each deviation as a mean deviation plus a sum of patterns:
\begin{equation}
d_i(c) = \bar d(c) + \sum_{k=1}^{K} a_{ik}\, v_k(c) + e_i(c)
\label{eq:pca}
\end{equation}
where $\bar d(c) = \frac{1}{n}\sum_i d_i(c)$ is the mean deviation of the $n$ training probes, $v_k$ are the orthonormal patterns, $a_{ik}$ the scores of probe $i$ and $e_i$ the part left out by the first $K$ patterns. The model predicts the $K$ scores instead of the 48 cell values, so the correction keeps the forms of real deviations and cannot fit noise in 48 separate numbers.

\begin{figure}[!t]
\centering
\includegraphics[width=\columnwidth]{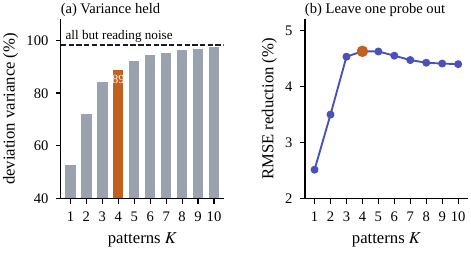}
\caption{Number of deviation patterns. (a) Share of the deviation variance held by the first $K$ patterns (116 probes); the dashed line marks the share left after removing the reading noise. (b) Leave-one-probe-out RMSE reduction of the model against the global curve with $K$ fixed, from the two building features.}
\label{fig:kselect}
\end{figure}

\begin{figure}[!t]
\centering
\includegraphics[width=\columnwidth]{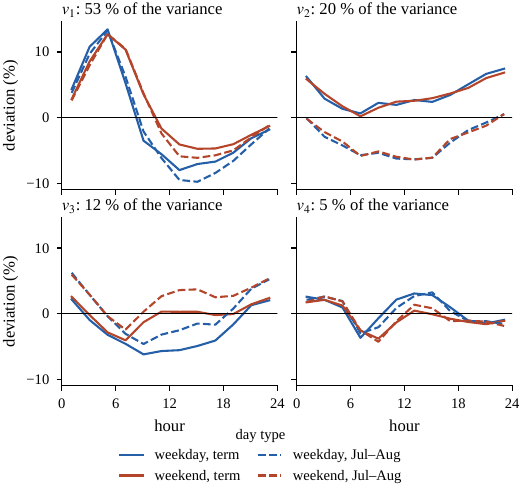}
\caption{The four deviation patterns of the model, scaled to one standard deviation of their score, for the four day types.}
\label{fig:patterns}
\end{figure}

The first four principal components, the patterns, hold 89\% of the deviation variance (Fig.~\ref{fig:kselect}a). The first is a night excess against a daytime deficit, the second opposes weekdays and weekends, the third raises the daytime of weekends and of July--August against that of term weekdays, and the fourth moves the morning against midday (Fig.~\ref{fig:patterns}). The reading noise holds only a small share of the variance, so the patterns beyond the fourth still describe real site structure, but the buildings cannot predict it: with $K$ fixed, the leave-one-probe-out reduction of the root-mean-square error (RMSE, defined in Section~\ref{sec:validation}) rises up to four patterns and then levels off or declines (Fig.~\ref{fig:kselect}b). Four patterns are therefore the smallest set that reaches the plateau, and the five-fold cross-validation that sets $K$ inside each fit picks four on all 116 probes.

\subsection{Predicting the Pattern Scores}\label{sec:inputs}

\begin{figure}[!t]
\centering
\includegraphics[width=0.75\columnwidth]{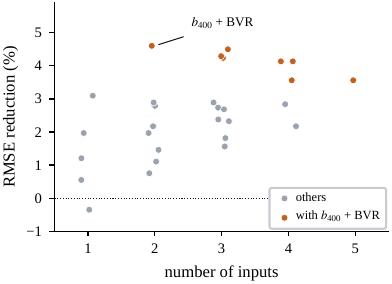}
\caption{Choice of the inputs, leave one probe out: RMSE reduction against the global curve of the building-informed shape model (ridge, $K$ tuned inside each fit) with each of the 31 combinations of the five environment features as inputs, against their number of inputs; combinations containing $b_{400}$ and the BVR in orange.}
\label{fig:inputsel}
\end{figure}

\paragraph{Choice of the inputs} The environment features act mostly on the weekly cycle. Sites with a few tall buildings behave like offices, which are empty at weekends, and sites with many small buildings like housing, consistent with the weekday excess of traffic in business districts \cite{wang2015traffic}. With city effects removed, the weekend contrast correlates most with the BVR, and the anisotropy has no effect on any shape descriptor. The selection over all 31 combinations of the five features, each probe left out, confirms this reading (Fig.~\ref{fig:inputsel}). The pair formed by the buildings within 400~m and the BVR reduces the RMSE most, by 4.6\%, and each feature added to the pair lowers the score slightly. The two features are strongly correlated (Pearson $r = 0.89$ between their log forms over the 116 probes) but pull in opposite directions: a larger BVR lowers the weekend level relative to weekdays, and more buildings raise it. The full model therefore describes the environment of a site with these two features only, the building count within 400~m and the BVR.

\begin{figure}[!t]
\centering
\includegraphics[width=\columnwidth]{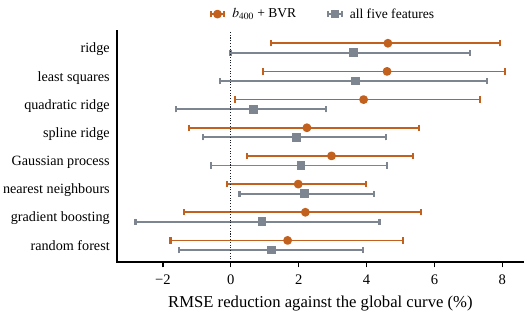}
\caption{Leave-one-probe-out RMSE reduction against the global curve of eight regressors from the inputs to the four pattern scores, with the two building features or all five features as inputs; bars show 95\% bootstrap intervals over probes.}
\label{fig:regressors}
\end{figure}

\paragraph{Choice of regressor} The regressor has to learn a weak relation between the inputs and the deviation from 116 probes: the buildings explain only part of a deviation that is itself a few percent of the shape. A flexible, nonlinear regressor has more parameters to fit to 116 probes and two inputs; when the inputs explain only a small part of the deviation, the variance it gains from fitting the training probes outweighs the bias it removes, so a linear map is expected to do best, and we tested that expectation. With the PCA of Section~\ref{sec:patterns} and $K = 4$ refitted inside each fold, we compared eight regressors from the two inputs to the four scores, each with its hyper-parameters tuned by inner cross-validation (Fig.~\ref{fig:regressors}). Least squares and the ridge reduce the RMSE by 4.6\%, and the six flexible regressors, quadratic and spline ridge, $k$-nearest neighbors, random forest, gradient boosting \cite{hastie2009} and a Gaussian process \cite{rasmussen2006}, by 1.7 to 3.9\%, four of them significantly less than the ridge. Adding the three other environment features only reduces the prediction. Since least squares and the ridge reach the same accuracy, the ridge is kept because its penalty stabilizes the coefficients when the inputs are correlated, as the two building features are here ($r = 0.89$). The ridge predicts the scores of probe $i$ as $a_i = B z_i + b_0$, from its standardized inputs $z_i = (\log(1 + b_{400}), \log(\mathrm{BVR} + 0.001))$. The coefficient matrix $B$ ($K \times 2$) and the intercepts $b_0$ are fitted on the $n$ training probes by minimizing:
\begin{equation}
\sum_{i=1}^{n} \left\| a_i - B z_i - b_0 \right\|^2 + \lambda \left\| B \right\|_F^2
\label{eq:ridge}
\end{equation}
where the penalty $\lambda$, set by generalized cross-validation, shrinks the coefficients toward zero.

\begin{figure*}[!t]
\centering
\includegraphics[width=\textwidth]{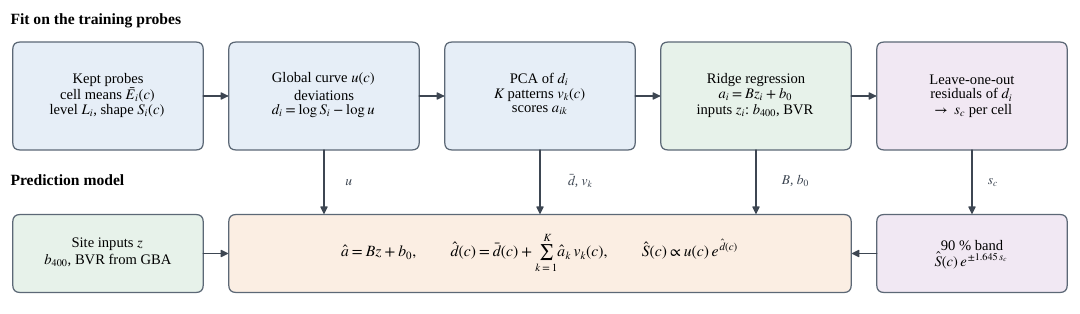}
\caption{The building-informed shape model. Top: the fit on the training probes. Bottom: the prediction model, which estimates the shape at a given location from its buildings alone, with the 90\% band of Section~\ref{sec:uq}.}
\label{fig:framework}
\end{figure*}

\subsection{Uncertainty Quantification}\label{sec:uq}

We describe the uncertainty of the predicted shape by a prediction interval for each calendar cell (hereafter the band), built to contain the true shape value $S(c)$ with a chosen probability $p$, its nominal coverage ($p = 0.9$ for a 90\% band). We treat the error of the predicted deviation at cell $c$ as Gaussian in log space, $d(c) - \hat d(c) \sim \mathcal{N}(0, s_c^2)$. The error then stays within $z_p$ standard deviations with probability $p$ ($z_p = 0.674$, 1.645 and 2.576 for $p = 0.5$, 0.9 and 0.99). Converted back from log space, the band of coverage $p$ is:
\begin{equation}
\hat S(c)\, e^{-z_p s_c} \;\leq\; S(c) \;\leq\; \hat S(c)\, e^{+z_p s_c}
\label{eq:band}
\end{equation}
with $\hat S(c)$ the predicted shape (Section~\ref{sec:full}). We take $s_c$ as the root-mean-square of the leave-one-out residuals at cell $c$, each training probe being predicted with \eqref{eq:pcr} fitted on the others as if it were a site without a probe. The band therefore covers both the error of the fitted model and the part of the site deviation that the inputs do not describe, unlike a confidence interval on the fitted model alone. It is calibrated over a population of sites: at a new site, the long-run mean shape $S(c)$ of a cell falls inside the band of coverage $p$ with a probability $p$ on average over sites and cells, while the readings of a given week scatter more widely around it.

The width $s_c$ gathers four sources of error: the site deviation that the inputs do not describe, the reading noise of the measured shape, the error of the model coefficients and patterns, and the error of the global curve. We size the last three separately and treat them as independent. The reading-noise variance is the mean of $(d^A - d^B)^2/4$ over the two halves of each record, split by alternate ISO weeks. The coefficient error is the variance of $\hat d$ over 300 bootstrap refits of the model, and the curve error the variance of $\log u$ over 300 bootstrap samples of the probes. The remainder, computed by difference, holds the site deviation together with any misspecification of the model or the calendar.

\subsection{Full Model}\label{sec:full}

Fig.~\ref{fig:framework} assembles the model. The fit on the training probes runs in four steps: the global curve $u$ and the deviations $d_i$ (Section~\ref{sec:shape}), the PCA \eqref{eq:pca} of the deviations with $K$ patterns chosen by five-fold cross-validation, the ridge regression \eqref{eq:ridge} from the inputs to the scores, and the width $s_c$ of the band from the leave-one-out residuals (Section~\ref{sec:uq}). On all 116 probes, it keeps $K = 4$ patterns with a penalty of 1.8, so the model has 8 coefficients, 4 intercepts and the 48 values of $s_c$.

At a given location, the surrogate model estimates the shape using only the building footprints and heights within 400~m. From them we compute the inputs $z$, predict the scores $\hat a = B z + b_0$ and rebuild the deviation and the shape:
\begin{equation}
\hat d(c) = \bar d(c) + \sum_{k=1}^{K} \hat a_k\, v_k(c), \qquad \hat S(c) \propto u(c)\, e^{\hat d(c)}
\label{eq:pcr}
\end{equation}
with $\hat S(c)$ rescaled to a mean of 1 over the 48 cells and the band \eqref{eq:band} around it.

\subsection{Validation and Metrics}\label{sec:validation}

\paragraph{Validation schemes} The building-informed shape model is validated with two schemes: leaving one probe out (116 folds) and 200 random 80/20 splits, each with 23 test probes. In each of them, the whole model, from the global curve to the band, is rebuilt from the training probes with all hyper-parameters tuned inside them, and the held-out probes are predicted from their buildings only. Leaving one probe out serves to compare models and inputs. No scheme holds out whole cities, since the aim is to transfer information between similar micro-environments in different cities.

\paragraph{Prediction error} With $r_{ic} = d_i(c) - \hat d_i(c)$ the residual of the log deviation of probe $i$ at a held-out cell $c$, a relative error of the cell value, the main metric is the RMSE of the residuals, pooled over the $N$ measured cells of the held-out probes. The median over probes of $\mathrm{RMSE}_i$, the RMSE of probe $i$ alone, describes a typical site. The global curve, free to any user, serves as the reference, with $\mathrm{RMSE}_u$ for $\hat d = 0$, and the gain of the surrogate model is the relative RMSE reduction:
\begin{equation}
\Delta = 1 - \frac{\mathrm{RMSE}}{\mathrm{RMSE}_u}
\label{eq:reduction}
\end{equation}

\paragraph{Uncertainty} The coverage at level $p$ is the share of held-out cells inside the band:
\begin{equation}
\mathrm{Cov}_p = \frac{1}{N}\sum_{i,c} \mathbf{1}\big[|r_{ic}| \leq z_p s_c\big]
\label{eq:coverage}
\end{equation}
computed over all cells from 50 to 99\%. Coverage alone cannot rank the band of the model against that of the global curve: both widths come from leave-one-out residuals, so both bands cover close to the nominal level. The two bands are therefore also compared by their half-widths $z_p s_c$: at equal coverage, the narrower band is the more informative.

\section{Results}\label{sec:results}

\begin{figure*}[!b]
\centering
\includegraphics[width=\textwidth]{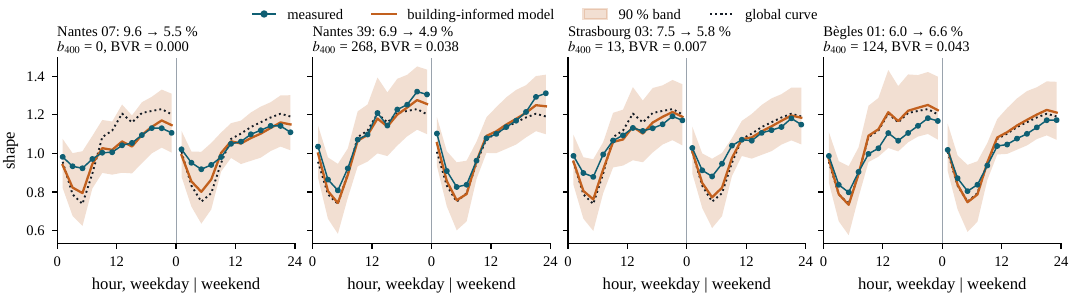}
\caption{The building-informed shape model on four of the 23 test probes of the best of the 200 random 80/20 splits, predicted by the model fitted on the other 93 probes: three of the largest gains and, on the right, a loss. Measured shape, prediction with its 90\% band and global curve, for term weekdays and weekends. Titles give the RMSE of the global curve and of the model, and the two inputs of the probe.}
\label{fig:holdout}
\end{figure*}

\subsection{Accuracy of the Predicted Shape}\label{sec:accuracy}

\begin{table}[H]
\caption{Accuracy of the Building-Informed Shape Model}
\label{tab:schemes}
\centering
\footnotesize
\setlength{\tabcolsep}{3pt}
\begin{tabular}{lrrrr}
\hline
 & \multicolumn{2}{c}{RMSE (\%)} & Reduction & Coverage \\
\cline{2-3}
Scheme & Curve & Model & (\%) & (\%) \\
\hline
Leave one probe out & 9.48 & 9.05 & 4.6 & 90.1 \\
Random 80/20 splits: & & & & \\
\quad worst & 8.26 & 8.86 & $-7.3$ & 89.8 \\
\quad median & 8.78 & 8.34 & 5.0 & 91.9 \\
\quad best & 8.08 & 7.14 & 11.6 & 95.7 \\
\hline
\end{tabular}
\vspace{2pt}

\parbox{\columnwidth}{\footnotesize Curve: global curve. Splits ranked by their RMSE reduction (23 test probes each). Coverage: test cells inside the 90\% band.}
\end{table}

\begin{figure}[!t]
\centering
\includegraphics[width=\columnwidth]{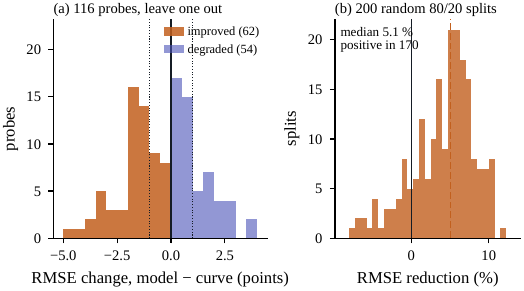}
\caption{(a) Change of the RMSE of each of the 116 probes from the global curve to the building-informed shape model, each probe left out in turn; negative values gain, and the dotted lines mark one point. (b) RMSE reduction against the global curve over 200 random 80/20 splits; dashed line: median.}
\label{fig:scores}
\end{figure}

Table~\ref{tab:schemes} gathers the scores of the building-informed shape model under the two validation schemes of Section~\ref{sec:validation}, and Fig.~\ref{fig:holdout} shows its predictions at four test probes. Leaving each probe out, the model lowers the pooled RMSE from 9.48 to 9.05\%, a reduction of 4.6\% against the global curve. Over 200 random 80/20 splits, the reduction has a median of 5.0\% and ranges from $-7.3\%$ in the worst split to 11.6\% in the best (Fig.~\ref{fig:scores}b). A single draw of 23 test probes is therefore a poor measure of the gain, and the leave-one-out figure, which tests every probe, is the more stable one. The band stays calibrated in every case, covering 89.8 to 95.7\% of the test cells. Behind these pooled figures, the gain varies across sites and across the calendar.

\paragraph{Across sites} The gain is spread over many sites but is not uniform (Fig.~\ref{fig:scores}a). A typical site sits below the pooled figures, because a few probes deviate far: the median per-probe RMSE goes from 7.6 to 7.1\%. Of the 62 probes that the model improves, 45 gain more than one point of RMSE, and of the 54 it degrades, 22 lose more than one point.

\begin{figure}[!t]
\centering
\includegraphics[width=0.82\columnwidth]{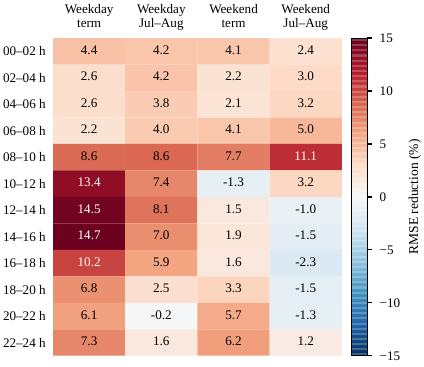}
\caption{RMSE reduction of the building-informed shape model against the global curve in each of the 48 calendar cells, each probe left out in turn.}
\label{fig:cellgain}
\end{figure}

\paragraph{Across the calendar} The gain concentrates on term weekdays (Fig.~\ref{fig:cellgain}). Between 10 and 18~h on a term weekday, the model lowers the RMSE of each cell by 10 to 15\%, and by 7.8\% on average over the 12 cells of that day type, against 4.8\% on July--August weekdays, 3.3\% on term weekends and 1.8\% on July--August weekends. The reduction is positive in 41 of the 48 cells, and the seven cells where it is negative, six of them on weekends, lose at most 2.3\%. The buildings thus tell most about the activity of working days, when offices and housing differ most, in line with the opposite effects of the BVR and of the building count on the weekly cycle (Section~\ref{sec:inputs}).

\paragraph{Examples} Fig.~\ref{fig:holdout} shows four test probes of the best split. Nantes\_07 has no building within 400~m, and Strasbourg\_03 few, with a building count and a BVR at the 12th and 11th percentiles. Both have a flatter daily cycle than the global curve, with a higher night and a lower weekday daytime, and the model flattens the curve accordingly: their mean weekday shape between 08 and 18~h falls from 1.16 for the curve to 1.05 and 1.11, the measured values, while the night trough is only partly raised. Nantes\_39, among the densest sites (89th percentile of the building count), has the opposite deviation, a stronger evening peak, which the model reproduces in part, with 1.28 at 20--22~h on a weekday against 1.32 measured and 1.23 for the curve. Bègles\_01 shows the limit of two inputs. With a building count and a BVR above the median, the model raises its daytime and evening slightly above the curve, whereas the site has a flatter cycle, so the prediction moves away from the readings (RMSE 6.0 to 6.6\%): its deviation does not follow its buildings.

\subsection{Comparison With Other Predictors}\label{sec:alternatives}

Table~\ref{tab:errors} ranks the building-informed shape model against two kinds of alternatives: more flexible regressors from the same two building features to the same four patterns, and predictions that use the probes of the target city. The model has the lowest pooled and median RMSE. The Gaussian process, gradient boosting, $k$-nearest neighbors and the random forest lower the RMSE of the global curve by 1.7 to 3.0\%, less than the ridge, as expected from the weak relation between the features and the deviation (Section~\ref{sec:inputs}). The city curve + ridge, the same model rebuilt on the mean deviation of the other probes of the city, lowers it by 1.4\%, and the city's own curve alone raises it by 0.7\%, so local probes add less to the global curve than the buildings, which are available everywhere. The gain also differs by city: 5.9\% in Nantes (53 probes) and 0.0\% in Bordeaux (23), while the other cities have too few probes to compare.

\begin{table}[!t]
\caption{Comparison of Shape Predictors, Leave One Probe Out (116 Probes, 5568 Cells)}
\label{tab:errors}
\centering
\footnotesize
\setlength{\tabcolsep}{4pt}
\begin{tabular}{lrrr}
\hline
 & RMSE & Median & Reduction \\
Prediction & (\%) & (\%) & (\%) \\
\hline
Building-informed shape model & 9.05 & 7.13 & 4.6 \\
Gaussian process & 9.20 & 7.38 & 3.0 \\
Gradient boosting & 9.27 & 7.33 & 2.2 \\
$k$-nearest neighbors & 9.29 & 7.35 & 2.0 \\
Random forest & 9.32 & 7.23 & 1.7 \\
City curve + ridge & 9.35 & 7.67 & 1.4 \\
Global curve & 9.48 & 7.56 & -- \\
\hline
\end{tabular}
\vspace{2pt}

\parbox{\columnwidth}{\footnotesize Median: median per-probe RMSE. The four regressors replace the ridge from $b_{400}$ and $\mathrm{BVR}$ to the four pattern scores (Fig.~\ref{fig:regressors}). City curve + ridge: the same patterns and ridge fitted on the deviations from the mean deviation of the other probes of each city.}
\end{table}

\begin{figure*}[!t]
\centering
\includegraphics[width=\textwidth]{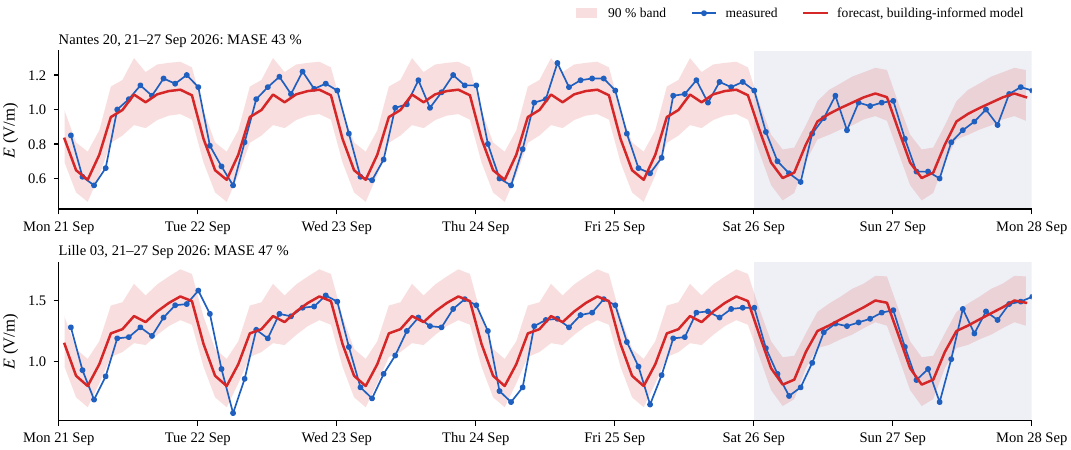}
\caption{The two probes with the lowest MASE of the one-year-ahead forecast: measured two-hour field (blue) and forecast $L\,\hat S\big(c(t)\big)$ of the building-informed shape model with the level of the probe over the year before (red), with its 90\% band; weekend shaded.}
\label{fig:forecast}
\end{figure*}

\subsection{Time Series Prediction}\label{sec:timeseries}

The building-informed shape, multiplied by the level of a probe over the past year, forecasts the field of a term week one year ahead, $\hat E(t) = L\,\hat S\big(c(t)\big)$, with the model fitted on the other probes over that year. This is a forecast at a measured site, since the level comes from the probe. It is scored against a persistence forecast that repeats the previous reading:
\begin{equation}
\mathrm{MASE} = \frac{\frac{1}{N}\sum_{j=1}^{N} \big|\hat E_j - E_j\big|}{\frac{1}{N-1}\sum_{j=2}^{N} \big|E_j - E_{j-1}\big|} \times 100\%
\label{eq:mase}
\end{equation}
where $E_j$ and $\hat E_j$ are the measured and predicted field of the $N$ readings of the week.

\begin{figure}[!t]
\centering
\includegraphics[width=\columnwidth]{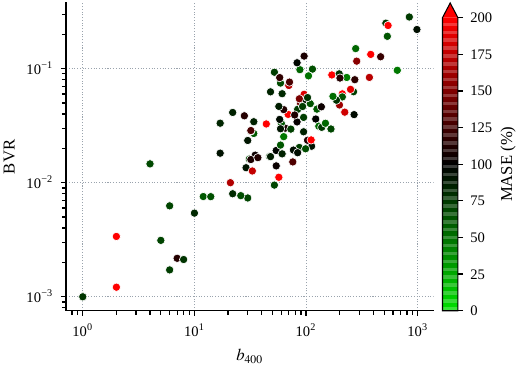}
\caption{The 116 probes in the plane of the two inputs, log axes, colored by the MASE of the one-year-ahead forecast of a term week, $\hat E(t) = L\,\hat S\big(c(t)\big)$ with the level of the probe over the year before; each probe has its own target week. Values above 200\% are shown at the top of the scale.}
\label{fig:mase}
\end{figure}

The forecast beats persistence at most probes (median MASE 86\%) and does better than the global curve. At the best probes it follows the daily cycle closely, including the night troughs and the weekend, and departs from the readings mainly at short spikes and in the depth of single nights (Fig.~\ref{fig:forecast}). Its largest errors occur at sites whose readings barely vary, and at probes whose level changed since the training year, which no shape model can foresee. These errors show no pattern in the plane of the two inputs (Fig.~\ref{fig:mase}).

\subsection{Uncertainty of the Predicted Shape}\label{sec:uqres}

\begin{figure}[!htb]
\centering
\includegraphics[width=0.82\columnwidth]{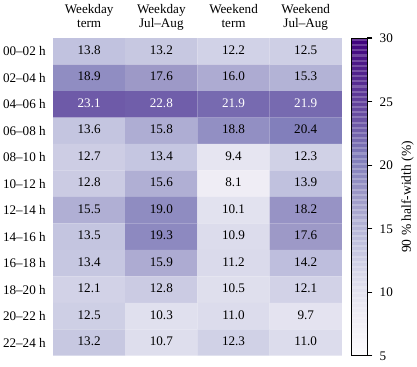}
\caption{Median half-width $z_{0.9}\, s_c$ of the 90\% band of the building-informed shape model in each calendar cell, in log units, each probe left out in turn.}
\label{fig:cellhw}
\end{figure}

The 90\% band covers 90.1\% of the held-out cells and follows its nominal level over the range of use, so the Gaussian band of Section~\ref{sec:uq} is calibrated on average over sites. It is not calibrated at each site: having the same width everywhere, it runs too narrow at the few probes that deviate most from the global curve. Its width follows how much the probes disagree in each cell (Fig.~\ref{fig:cellhw}). It is widest before dawn and narrowest on weekend mornings, in the same cells as the band of the global curve alone, so that it reflects the differences between sites more than the errors of the model. The model narrows the band where it gains most in RMSE, on term weekday afternoons, and barely on July--August weekends, where the buildings say little about the deviation. Table~\ref{tab:budget} splits the remaining error into four sources: the reading noise of the measured shape, estimated from the alternate-week halves of each record; the error of the model coefficients, from bootstrap refits of the model; the error of the global curve, from bootstrap samples of the probes; and the remainder, the site deviation that the two inputs do not describe, which holds 95\% of the variance. More probes of the same kind would therefore barely narrow the band, which only inputs that describe more of each site can shrink.

\begin{table}[H]
\caption{Error Budget of the Predicted Deviation, Leave One Probe Out (116 Probes)}
\label{tab:budget}
\centering
\footnotesize
\setlength{\tabcolsep}{4pt}
\begin{tabular}{lrr}
\hline
Component & RMSE & Share \\
\hline
Deviation from the global curve, no model & 9.5\% & -- \\
Residual after the building-informed model & 9.0\% & 100\% \\
\quad remainder: site deviation the inputs miss & 8.8\% & 94.9\% \\
\quad model coefficients & 1.4\% & 2.4\% \\
\quad reading noise & 1.2\% & 1.8\% \\
\quad global curve & 0.8\% & 0.8\% \\
\hline
\end{tabular}
\vspace{2pt}

\parbox{\columnwidth}{\footnotesize RMSE over all probes and measured cells, in log units, with the curve rebuilt without the probe (9.4\% with it); it exceeds the median per-probe RMSE (7.1\%) because a few probes deviate far. Share: of the residual variance.}
\end{table}

\section{Conclusion}

In this article, we proposed a building-informed surrogate model for the temporal shape of outdoor RF-EMF exposure built from the records of 116 monitoring probes in nine French cities. We split the field of each probe into a site level, a global calendar curve over 48 cells and a site deviation from that curve. The level holds most of the variance of the readings, but the deviation belongs to the site: it repeats between alternate weeks of a record, and the city of the probe explains little of it. The model predicts this deviation from two open building features, the number of buildings within 400~m and the built-volume ratio, through four deviation patterns and a ridge regression. It needs no antenna register, traffic counter or population data, so it can run wherever building footprints and heights exist.

Leaving each probe out, the model lowered the RMSE of the global curve by 4.6\%, with a median of 5.0\% over 200 random 80/20 splits. The gain concentrated on term weekdays, up to 15\% per cell between 10 and 18~h, when offices and housing differ most, and the two features move the weekly cycle in opposite directions. A Gaussian process, gradient boosting, $k$-nearest neighbors and a random forest fed with the same features gained 1.7 to 3.0\%, and the same model rebuilt on the curve of the target city 1.4\%. With 116 probes and a weak relation between the buildings and the deviation, the ridge did best, and local probes added less than the buildings. Multiplied by the level of a probe over the past year, the predicted shape forecast a term week one year ahead better than persistence at most probes.

The 90\% band covered 90.1\% of the held-out cells, and between 89.8 and 95.7\% over the random splits. It narrowed most where the model gained most, on term weekday afternoons. The error budget assigns 95\% of the remaining variance to site deviation that the two building features do not describe, and less than 5\% to reading noise, model coefficients and the global curve together. More probes of the same kind would barely narrow the band; inputs that describe more of each site would.

The model predicts the shape only, and the level, which dominates the field, must come from another source. The band has one width for every site and runs too narrow at the sites that deviate most. We selected the features on the probes that we then scored, all probes lie in French cities, and the broadband two-hour readings neither separate the frequency bands nor capture shorter events. Future work will test the model in other countries and add inputs that describe the activity around each site, such as the per-tile mobile traffic of NetMob23 \cite{martinezdurive2023netmob}, together with a band whose width depends on the site. Combined with a spatial model of the level such as ExposNet \cite{zhang2026exposnet}, the predicted shape would give the exposure at any place and any time of the week.

\bibliographystyle{IEEEtran}
\bibliography{refs}

\end{document}